\documentclass[11pt,reqno]{amsart}
\usepackage[a4paper,margin=30mm]{geometry}
\usepackage{amssymb}
\usepackage[hidelinks]{hyperref}
\usepackage{cleveref}
\usepackage{xcolor}

\def\final{1}
\ifdefined\final
\newcommand{\todo}[1]{}
\newcommand{\nnote}[1]{}
\newcommand{\tnote}[1]{}
\else
\newcommand{\todo}[1]{{\color{red!50!black}\em \small [TODO: #1]}}
\newcommand{\nnote}[1]{{\color{yellow!50!black}\em \small [Neil: #1]}}
\newcommand{\tnote}[1]{{\color{blue!50!black}\em \small [Tim: #1]}}
\fi

\newcommand{\R}{\mathbb{R}}
\newcommand{\Rplus}{\mathbb{R}_{\geq 0}}
\newcommand{\Rplusplus}{\mathbb{R}_{> 0}}

\theoremstyle{definition}
\newtheorem{definition}{Definition}

\makeatletter
\renewcommand\paragraph{\@startsection{paragraph}{4}{\z@}%
  {\medskipamount}{-.5em}{\normalfont\bfseries}}
\makeatother

\newtheorem{theorem}{Theorem}
\newtheorem{lemma}{Lemma}
\theoremstyle{remark}

\title{Computing thin flows in dynamic equilibria via linear exchange markets}
\author[Cominetti]{Roberto Cominetti}
\address[Roberto Cominetti]{Universidad Cat\'olica de Chile}
\email{roberto.cominetti@uc.cl}
\author[Correa]{Jos\'e Correa}
\address[Jos\'e Correa]{Universidad de Chile}
\email{correa@uchile.cl}
\author[Cristi]{Andr\'es Cristi}
\address[Andr\'es Cristi]{EPFL}
\email{andres.cristi@epfl.ch}
\author[Olver]{Neil Olver}
\address[Neil Olver]{London School of Economics and Political Science}
\email{N.Olver@lse.ac.uk}
\author[Oosterwijk]{Tim Oosterwijk}
\address[Tim Oosterwijk]{Vrije Universiteit Amsterdam}
\email{t.oosterwijk@vu.nl}
\author[Vargas~Koch]{Laura Vargas~Koch}
\address[Laura Vargas Koch]{RWTH Aachen University}
\email{vargaskoch@gdm.rwth-aachen.de}
\date{}

\begin{document}

\begin{abstract}
In the fluid queueing model of dynamic traffic, an equilibrium (where each user's chosen route is quickest, given the queueing delays induced by the overall flow) evolves in a sequence of linear phases. In each phase, the
direction of the equilibrium is the solution of a \emph{thin flow with
resetting}, so computing equilibria reduces to repeatedly computing thin
flows. This note describes a strongly polynomial algorithm for computing a thin flow with resetting via a (simple in hindsight) reduction to linear exchange markets.
The reduction was obtained by Fable 5.2 and Astra 6.2.
\end{abstract}
\maketitle

\section{Introduction}

Flows over time model traffic in which the time dimension is essential:
users enter the network at different moments, and the delays they experience
depend on the congestion they encounter on the way, as in morning rush-hour
traffic. The fluid queueing (or Vickrey bottleneck) model~\cite{Vickrey} is
the most studied model of this kind. In its single-commodity version, flow
enters a network at a source $s$ at a constant rate $u_0>0$ and travels to a
sink $t$. Each arc $e$ has a \emph{transit time} $\tau_e\geq 0$ and a
\emph{capacity} $\nu_e>0$; as is standard, we assume that every directed
cycle has positive total transit time. Whenever the inflow into an arc exceeds its
capacity, a queue builds up at its entrance; as long as the queue is nonempty,
flow leaves it at rate $\nu_e$. Flow entering the arc thus waits in the
queue and then needs time $\tau_e$ to traverse the arc.

Formally, a flow over time is given by inflow and outflow rates
$f^+_e(\xi)$ and $f^-_e(\xi)$ for each arc $e$ and time $\xi\geq 0$, with
cumulative versions $F^+_e(\xi)=\int_0^\xi f^+_e(\xi')\,\mathrm{d}\xi'$ and $F^-_e(\xi)=\int_0^\xi f^-_e(\xi')\,\mathrm{d}\xi'$. 
Flow is conserved at
every vertex other than $s$ and $t$, and the \emph{queue} of $e$ at time
$\xi$ has volume $z_e(\xi)=F^+_e(\xi)-F^-_e(\xi+\tau_e)$. The queue
operates at capacity whenever it is nonempty:
\[
  f^-_e(\xi+\tau_e)=
  \begin{cases}
    \nu_e & \text{if } z_e(\xi)>0,\\
    \min\{f^+_e(\xi),\nu_e\} & \text{if } z_e(\xi)=0,
  \end{cases}
\]
so that $z_e$ grows at rate $f^+_e(\xi)-\nu_e$ while positive, and at rate
$\max\{f^+_e(\xi)-\nu_e,0\}$ when empty. In particular, flow entering $e$
at time $\xi$ leaves it at time $\xi+z_e(\xi)/\nu_e+\tau_e$.

The flow consists of infinitesimal particles. For a departure time
$\theta\geq 0$, the \emph{earliest arrival time} at $w$ of a particle
leaving $s$ at time $\theta$ is given by $\ell_s(\theta)=\theta$ and, for $w\neq s$, by
\[
  \ell_w(\theta)=\min_{e=vw\in E}\Bigl(\ell_v(\theta)
    +\frac{z_e(\ell_v(\theta))}{\nu_e}+\tau_e\Bigr).
\]
An arc is \emph{active} at departure time $\theta$ if it attains this
minimum, i.e., it lies on a quickest path from $s$ for particles leaving at
time $\theta$, and \emph{resetting} if in addition such particles find a
queue when entering it as early as possible. In a \emph{dynamic equilibrium} (or \emph{Nash flow over
time}), almost all flow travels only along arcs that are active at its departure
time. In this case
the active arcs $E'_\theta$ and the resetting arcs $E^*_\theta$ are
determined by the labels alone~\cite{CCL}:
$e=vw$ is active if $\ell_w(\theta)\geq\ell_v(\theta)+\tau_e$, and
resetting if the inequality is strict.

Let $x_e(\theta)=F^+_e(\ell_v(\theta))$ for $e=vw$; in an equilibrium, this
is the amount of flow among particles departing before $\theta$ that uses
$e$, and $x(\theta)$ is an $s$--$t$ flow of value $u_0\theta$.
Koch and Skutella~\cite{KS} showed that $\ell$ and $x$ are piecewise linear,
and that in each linear phase the derivatives $(\ell',x')$ form a
\emph{thin flow with resetting} (defined below) for the current
\emph{configuration} $(E'_\theta,E^*_\theta)$. Cominetti, Correa and
Larr\'e~\cite{CCL} showed that equilibria are characterized by these
conditions together with a normalization, and that normalized thin flows
exist and have unique labels. An equilibrium can thus be constructed phase
by phase: given $\ell(\theta)$, compute the thin flow for the current
configuration, and extend $\ell$ and $x$ linearly in that direction until
the configuration changes.

Our main result is a strongly polynomial time algorithm for the computation of a thin flow with resetting. We will demonstrate that for a slightly more general notion of thin flows introduced in~\cite{OSV}.
Let $G=(V,E)$ be a digraph with source $s$, sink $t$ and capacities
$\nu_e>0$, and let $u_0>0$.
\begin{definition}\label{def:configuration}
A \emph{configuration} is a pair $(E',E^*)$ with
$E^*\subseteq E'\subseteq E$; it is \emph{valid} if
\begin{enumerate}
  \item[(i)] every vertex is reachable from $s$ in $(V,E')$,
  \item[(ii)] every arc of $E^*$ lies on an $s$--$t$ path in $(V,E')$, and
  \item[(iii)] no arc of $E^*$ lies on a directed cycle in $(V,E')$.
\end{enumerate}
\end{definition}
The configurations arising in an equilibrium are valid, and have the additional property that $(V,E')$ is
acyclic, by our assumption on transit times.
For $e\in E'$ define
\[
  \rho_e(a,z)=
  \begin{cases}
    z/\nu_e & e\in E^*,\\
    \max\{a,z/\nu_e\} & e\in E'\setminus E^*.
  \end{cases}
\]
A \emph{thin flow with resetting} (or just \emph{thin flow}) for $(E',E^*)$ consists of a nonnegative
static $s$--$t$ flow $x'$ of value $u_0$ supported on $E'$ and labels
$\ell'\in\R^V$ satisfying
\begin{align}
    \ell'_w &\leq \rho_e(\ell'_v,x'_e) &&  \qquad \text{for all } e=vw\in E', \label{eq:ineq}\\
    \ell'_w &= \rho_e(\ell'_v,x'_e) && \qquad \text{for all } e=vw\in E',\ x'_e>0, \label{eq:used}\\
  \ell'_s &= 1. \notag
\end{align}
A thin flow $(x',\ell')$ is \emph{maximal} if $\ell'$ is pointwise maximal,
i.e., there is no thin flow $(y',h')$ for $(E',E^*)$ with $h'\geq\ell'$ and
$h'\neq\ell'$. For every valid configuration, a maximal thin flow exists and
its labels are unique~\cite{OSV}. If $(V,E')$ is acyclic, maximal thin flows
coincide with the \emph{normalized} thin flows of Cominetti, Correa and
Larr\'e~\cite{CCL}, which are required to satisfy
$\ell'_w=\min_{e=vw\in E'}\rho_e(\ell'_v,x'_e)$ for all $w\neq s$~\cite{OSV}.
If $(V,E')$ contains cycles, this normalization need not determine the labels; see~\cite{OSV} for an example. General valid configurations are needed in the analysis of long-term behavior in~\cite{OSV}.

Koch and Skutella~\cite{KS} gave a polynomial algorithm for the
case without resetting ($E^*=\emptyset$), based on repeated sparsest cut
computations. On series-parallel networks,
Kaiser~\cite{Kaiser} gave a polynomial algorithm that computes thin flows
with resetting for all flow values simultaneously. We show the following.

\begin{theorem}\label{thm:main}
Given an instance $G$ with rational data, and a valid configuration $(E',E^*)$,
a maximal thin flow with resetting for $(E',E^*)$ can be computed in strongly polynomial time.
\end{theorem}

We remark that this does not yield a polynomial-time algorithm for computing an equilibrium, since the number of phases can be very large: exponential in the size of the network~\cite{CCO} or even infinite~\cite{MOY}.

The algorithm is obtained by a reduction to a \emph{linear exchange market}, where (strongly) polynomial algorithms are known.
Such a market consists of a set $I$ of traders and a set $J$ of divisible goods.
Each trader $i\in I$ arrives with an \emph{endowment} $w_i\in\Rplus^J$,
owning $w_{ij}$ units of good $j$,
and has a linear utility function $u_i$:
a bundle $y_i\in\Rplus^J$ is worth $\sum_j u_{ij}y_{ij}$ to trader $i$,
where the \emph{utility coefficient} $u_{ij}\geq 0$ is the value to $i$ of one unit of good $j$.
We assume that each trader has a nonzero endowment and a nonzero utility vector,
and that every good has positive total supply.

Given positive prices $p\in\Rplusplus^J$,
each trader sells its endowment, obtaining a budget of $p^\top\cdot w_i$,
and buys a bundle of maximum utility among those it can afford.
Because utilities are linear, the optimal bundles are easy to describe:
trader $i$ spends its whole budget on goods $j$ with the largest utility per unit of money $u_{ij}/p_j$,
and may split its spending arbitrarily among such goods.
An \emph{equilibrium} consists of prices $p$ and optimal bundles $y_i$ such that every good is exactly used up,
i.e., $\sum_i y_{ij}=\sum_i w_{ij}$ for every $j$.
Equivalently: for every good, the total amount spent on it equals the total value of its supply.
Prices are \emph{market clearing} if they are the prices of some equilibrium.

We can associate a directed graph $D$ with a market that has a vertex for each good, and an arc 
$j\to k$ for each trader that values $j$ (i.e., $u_{ij}>0$) and owns some of $k$ (i.e., $w_{ik}>0$).
We call the market \emph{strongly connected} if its associated digraph is strongly connected.
In a strongly connected market an equilibrium always exists~\cite{Gale}.

Jain~\cite{Jain} gave an exact polynomial-time algorithm via convex
programming. Duan and Mehlhorn~\cite{DM} gave a combinatorial algorithm that
adjusts prices and computes maximum flows. Garg and V\'egh~\cite{GV}
provide a variant of this algorithm that runs in strongly polynomial time.

One minor technical addition is needed:
since we are after maximal thin flows, and labels will correspond to prices,
we must compute \emph{maximal} market-clearing prices, rather than an arbitrary equilibrium.
Clearing prices are invariant under scaling,
so we normalize by fixing the price of one good to~$1$.
The normalized clearing prices then form a lattice under pointwise minimum and maximum;
this holds more generally under gross substitutes~\cite[Corollary~1]{PS}.
We show that in any strongly connected market,
any equilibrium can be efficiently turned into one with maximal prices.

\section{The reduction}\label{sec:reduction}

Fix a valid configuration $(E',E^*)$.
We first make the following assumption:
\begin{equation}\label{eq:assumption}
    \text{Every vertex can reach $t$ in $(V,E')$.}
\end{equation}
We will remove this assumption at the end of the section. Vertices which cannot reach $t$ on a quickest path receive no flow, and it turns out to be straightforward to extend a solution on the part of the network that can reach $t$. 

\paragraph{The market.}
Add a resetting return arc $ts$ of capacity $u_0$ to $(V,E')$.
There is one good per vertex and one trader per arc of this augmented graph.
The trader for $e=vw$ owns $\nu_e$ units of good $w$,
and has utility coefficient $u_{ev}=1$ for good $v$;
if $e$ is non-resetting, also $u_{ew}=1$.
All other utility coefficients are zero.
The market graph $D$ contains every arc of the augmented graph $(V,E'\cup \{ts\})$.
Since every vertex is reachable from $s$ in $(V,E')$ and, by assumption~\eqref{eq:assumption}, can reach $t$, adding the return arc $ts$ makes the graph, and thus also the market, strongly connected.

\begin{lemma}\label{lem:correspondence}
Let $p\in\Rplusplus^V$ with $p_s=1$, and let $x'\in\Rplus^{E'}$.
Then $(x',p)$ is a thin flow if and only if
there is an equilibrium at prices $p$ in which,
for each $e=vw\in E'$, trader $e$ spends $x'_e$ on good $v$ and the rest of its budget on good $w$.
\end{lemma}

\begin{proof}
The budget of the trader for $e=vw$ is $\nu_e p_w$,
and at positive prices it spends only on goods it values,
so every equilibrium allocation has the stated form for some $x'$.
On a resetting arc, optimality requires $x'_e=\nu_e p_w$.
On a non-resetting arc, the trader buys the cheaper of its two goods and can split its budget in a tie.
Thus
\[
  x'_e=\nu_e p_w \ \text{if }p_v<p_w,\qquad
  0\leq x'_e\leq\nu_e p_w \ \text{if }p_v=p_w,\qquad
  x'_e=0 \ \text{if }p_v>p_w .
\]
In each case the budget rule is equivalent to~\eqref{eq:ineq} and~\eqref{eq:used} on $e$ with labels $p$.
The return trader spends its whole budget $u_0p_s=u_0$ on $t$; set $x'_{ts}=u_0$.
The money spent on good $z$ is
$\sum_{e\in\delta^+(z)}x'_e+\sum_{e\in\delta^-(z)}(\nu_e p_z-x'_e)$,
where $\delta^+(z)$ and $\delta^-(z)$ refer respectively to the outgoing and incoming arcs of $z$ in the augmented graph,
while the value of its supply is $\sum_{e\in\delta^-(z)}\nu_e p_z$.
Hence clearing at each good is exactly flow conservation in the augmented graph,
and deleting the return arc identifies these circulations with $s$--$t$ flows of value $u_0$ on $E'$.
\end{proof}

By \Cref{lem:correspondence}, it suffices to compute the pointwise greatest clearing prices with $p_s=1$,
together with an equilibrium allocation at those prices.
As discussed in the introduction, these can be computed efficiently.
We prove the following theorem in \Cref{sec:prices},
by applying the algorithm of Garg and V\'egh~\cite{GV} and then solving a shortest path problem.

\begin{theorem}\label{thm:prices}
Given a strongly connected linear exchange market with rational data and
a good $v$, one can compute in strongly polynomial time the pointwise
greatest market-clearing prices subject to $p_v=1$, together with an
equilibrium allocation at those prices.
\end{theorem}

Under assumption~\eqref{eq:assumption}, \Cref{lem:correspondence} and \Cref{thm:prices} immediately give \Cref{thm:main}:
the greatest clearing prices with $p_s=1$,
together with the flow read off from an equilibrium allocation at those prices,
form a maximal thin flow.

\paragraph{Vertices that cannot reach $t$.}
Now let $(E',E^*)$ be an arbitrary valid configuration.
Let $W$ be the set of vertices that can reach $t$ in $(V,E')$,
and let $F$ consist of the arcs of $E'$ with both endpoints in $W$.
Then $s,t\in W$, no arc of $E'$ enters $W$, and every resetting arc belongs to $F$, by condition~(ii).
Every path ending in $W$ lies entirely in $W$.
Hence $(F,E^*)$ is a valid configuration on $W$ in which every vertex can reach $t$.

The next lemma shows how to extend a maximal thin flow on $W$ to a maximal thin flow on all of $V$.
Because no flow can leave $W$, we can set $x'_e = 0$ for all $e \in E'\setminus F$. 
The thin flow conditions outside $W$ are then simple, just saying that labels cannot increase on arcs of $E' \setminus F$.
\begin{lemma}\label{lem:extension}
Let $(x',h')$ be a maximal thin flow for $(F,E^*)$ on $W$ with $h'>0$.
Extend $x'$ to $E'$ by $x'_e = 0$ for all $e \in E' \setminus F$.
For $z\in V$, let $R_z$ be the set of vertices in $W$ that can reach $z$ in $(V,E'\setminus F)$,
and let $\ell'_z=\min_{v\in R_z}h'_v$.
Then $(x',\ell')$ is a maximal thin flow for $(E',E^*)$.
\end{lemma}

\begin{proof}
For any $z\in V$, condition~(i) of \Cref{def:configuration} gives an $s$--$z$ path in $(V,E')$;
its last vertex in $W$ belongs to $R_z$, so $R_z\neq\emptyset$.
Hence $\ell'$ is well defined, and $\ell'>0$ since $h'>0$.
No arc of $E'\setminus F$ has its head in $W$, so for $z \in W$, $R_z=\{z\}$ and $\ell'_z=h'_z$.

We first show that $(x',\ell')$ is a thin flow.
The flow $x'$ is an $s$--$t$ flow of value $u_0$ on $E'$, and $\ell'_s=h'_s=1$.
Conditions \eqref{eq:ineq} and~\eqref{eq:used} hold on $F$, since $\ell'$ extends $h'$.
An arc $e=vw\in E'\setminus F$ is non-resetting and carries no flow,
so we only need~\eqref{eq:ineq}, which states that $\ell'_w\leq\max\{\ell'_v,0\}$.
This holds because $R_v\subseteq R_w$, and so $\ell'_w\leq\ell'_v$.

Now let $(y',\lambda')$ be a thin flow for $(E',E^*)$ with $\lambda'\geq\ell'$; we show that $\lambda'=\ell'$.
Since $s,t\in W$ and no arc enters $W$, flow conservation shows that no flow leaves $W$.
So $y'$ restricted to $F$ is an $s$--$t$ flow of value $u_0$,
and $(y'|_F,\lambda'|_W)$ is a thin flow for $(F,E^*)$ with $\lambda'\geq h'$ on $W$; hence $\lambda'=h'$ on $W$ by maximality of $h'$.

\smallskip

We next show that $\lambda'_w\leq \lambda'_v$ for every arc $vw\in E'\setminus F$.
The flow $y'$ on arcs outside $W$ is a circulation of non-resetting arcs.
By~\eqref{eq:used}, labels do not decrease along its positive arcs,
so they are constant around each positive cycle,
and $\lambda'_w=\lambda'_v$ for every arc $vw$ outside $W$ with $y'_{vw}>0$.
Every other arc $vw\in E'\setminus F$ carries no flow,
so \eqref{eq:ineq} gives $\lambda'_w\leq\max\{\lambda'_v,0\}=\lambda'_v$, since $\lambda'\geq\ell'>0$.

For any $z\in V$ and $v\in R_z$, chaining these inequalities along a $v$--$z$ path in $(V,E'\setminus F)$ gives $\lambda'_z\leq \lambda'_v=h'_v$.
Hence $\lambda'\leq\ell'$, and so $\lambda'=\ell'$.
\end{proof}

\begin{proof}[Proof of \Cref{thm:main}]
Apply \Cref{thm:prices} with $v=s$ to the market for $(W,F)$,
and read off a flow $x'$ at the resulting prices $h'$ by \Cref{lem:correspondence}.
Then $(x',h')$ is a thin flow on $(W,F)$ with $h'>0$.
It is maximal by \Cref{lem:correspondence}, since $h'$ is the greatest clearing price vector with $h'_s=1$.
Now extend $(x',h')$ to a maximal thin flow $(x', \ell')$ for $(E',E^*)$ by \Cref{lem:extension}.
The labels $\ell'$ are easily computed from $h'$ by graph search.

The running time is dominated by the market computation.
The market has at most $|E'|+1$ traders, each endowed with a single good.
The resulting algorithm requires $O(|E'|^{10}\log^2(|E'|+1))$ arithmetic operations using~\cite{GV}.
(The weakly polynomial algorithm of Duan, Garg and Mehlhorn~\cite{DGM} instead gives $O(|E'|^6\log^2(|E'|U))$ arithmetic operations, where $U=\max\{\max_e\nu_e,u_0\}$ for integral data.)
\end{proof}

\section{Computing maximal clearing prices}\label{sec:prices}

\begin{proof}[Proof of \Cref{thm:prices}]
By the standard reduction of splitting traders and rescaling units~\cite{DGV},
we may assume that the market has the form used by Garg and V\'egh~\cite{GV}:
goods and traders are both indexed by $I$, and trader $i$ owns one unit of good $i$.
This reduction rescales each price by a positive constant, so it preserves maximality of clearing prices.
Then $D$ has an arc $j\to i$ whenever $u_{ij}>0$.

Compute an equilibrium $(p,y)$ by the strongly polynomial algorithm of~\cite{GV},
and scale $p$ so that $p_v=1$.
Here $y_{ij}$ denotes the quantity of good $j$ allocated to trader $i$.
We will raise the prices as much as possible while ensuring that $y$ remains an equilibrium allocation; this will turn out to be a shortest path problem.
Let $U_i=\sum_j u_{ij}y_{ij}>0$.
For each arc $e:j\to i$ of $D$, let $c_e=U_i p_j/(p_i u_{ij})$.
This is the ratio between the utility per unit of money that trader $i$ obtains, $U_i/p_i$, and that offered by good $j$, $u_{ij}/p_j$.
Since $y_i$ is optimal at $p$, trader $i$ cannot do better by spending its budget $p_i$ on $j$,
so $U_i\geq p_iu_{ij}/p_j$, that is, $c_e\geq 1$.
In particular, $c_e=1$ means that $j$ is among $i$'s best goods, and $c_e>1$ is the factor by which the price of $i$ relative to $j$ can increase before $j$ becomes a best good for $i$.
Let
\[
   d_i:=\min_{P}\prod_{e\in P}c_e ,
\]
where the minimum is over all $v$--$i$ paths $P$ in $D$,
and set $q_i=p_id_i$.
Every good is reachable from $v$, and $d_v=1$ by the empty path, so $q_v=1$.

We first show that $q$ is market clearing, with equilibrium allocation $y$.
For each arc $e:j\to i$, appending $e$ to a path gives $d_i\leq c_e d_j$, which rearranges to
\begin{equation}\label{eq:utility}
   q_i u_{ij} \leq U_i q_j ,
\end{equation}
and this holds trivially if $u_{ij}=0$.
Summing~\eqref{eq:utility} over $j$ with weights $y_{ij}/U_i$ gives $q_i\leq q\cdot y_i$.
Since $y$ clears, these inequalities sum to equality over $i$, so each is tight.
Each $y_i$ is thus affordable at $q$,
and~\eqref{eq:utility} bounds the utility of any affordable bundle by $U_i$.
Hence $y$ is an equilibrium allocation at $q$.

Now let $\tilde q$ be any clearing prices with $\tilde q_v=1$.
By Gale's Theorem, each trader attains the same utility at all equilibria~\cite{Gale,DGV},
so spending its budget $\tilde q_i$ on $j$ yields at most $U_i$:
$\tilde q_i u_{ij}\leq U_i\tilde q_j$.
Writing $\tilde r_i=\tilde q_i/p_i$, this says $\tilde r_i\leq c_e\tilde r_j$ for each arc $e:j\to i$.
Chaining along a $v$--$i$ path from $\tilde r_v=1$ gives $\tilde r_i\leq d_i$, so $\tilde q\leq q$.

Since $c_e\geq1$, Dijkstra's algorithm computes $d$ by rational multiplication and comparison.
Each tentative distance is a product of at most $|I|$ multipliers,
so the intermediate numbers have polynomial encoding length.
\end{proof}

\subsection*{AI usage statement and discussion}
Both Claude Fable 5.2 and Astra 6.2 found the reduction to linear exchange markets.
We only claim an expository contribution.
The authors simplified the arguments through further interactions with Claude Opus 5.5 and Astra 6.2, rewriting and editing the draft to obtain this manuscript.

Simultaneously, the third author provided Astra 6.2 with notes on a previous approach: a proposal for a contraction map with thin flows as the unique fixed points. 
Although Astra found that the suggested mapping did not suffice, it found a different mapping that did work, and demonstrated a polynomial-time algorithm via the ellipsoid method.

The reduction to linear exchange markets is, in hindsight, extremely simple, but missed by all of us for many years. 
The fourth author spent some time looking for a convex program for which the KKT conditions encode the thin flow conditions.
Linear exchange markets \emph{do} have a convex formulation~\cite{Jain,DGV}, which gives a (non-obvious) convex formulation for thin flows. 
But the KKT conditions are not the correct route to encoding the equilibrium conditions.

\bibliographystyle{amsplain}
\bibliography{refs}
\end{document}